\documentclass[aps,prresearch,twocolumn,superscriptaddress,longbibliography,nofootinbib]{revtex4-2}
\usepackage{amsmath,amssymb,bm,graphicx,booktabs,xcolor}
\usepackage[colorlinks=true,linkcolor=blue,citecolor=blue,urlcolor=blue]{hyperref}

\newtheorem{proposition}{Proposition}
\newtheorem{lemma}{Lemma}
\newcommand{\Hd}{H_{\delta}}
\newcommand{\Heff}{H_{\mathrm{eff}}}
\newcommand{\ket}[1]{|#1\rangle}
\newcommand{\bra}[1]{\langle #1|}
\newcommand{\ev}[1]{\langle #1\rangle}

\begin{document}

\title{Inverse-free shift-invert imaginary-time evolution for excited-state preparation}

\author{Yu-Hao Chen}
\email{d13222001@ntu.edu.tw}
\affiliation{Department of Physics, National Taiwan University, Taipei, Taiwan}
\affiliation{Department of Artificial Intelligence, Chang Gung University, Taoyuan, Taiwan}
\author{Renata Wong}
\email[Corresponding author: ]{renata.wong@cgu.edu.tw}
\affiliation{Department of Artificial Intelligence, Chang Gung University, Taoyuan, Taiwan}
\affiliation{Department of Neurology, Chang Gung Memorial Hospital, Keelung, Taiwan}
\affiliation{Artificial Intelligence Research Center, Chang Gung University, Taoyuan, Taiwan}

\date{}

\begin{abstract}
Preparing eigenstates near a chosen energy helps probe thermalization and localization in disordered quantum systems. The existing inverse-free shift-invert method fits a new state at each time step by nonlinear least squares. We derive a linear circuit update equivalent to the first Gauss-Newton step of this fit. The update uses matrix elements of the shifted Hamiltonian and its square. We prove that the objective, the signed harmonic Rayleigh quotient, decreases or stays constant along the exact continuous evolution restricted to the circuit. The same measurements show how much of the ideal rate of decrease the circuit captures. We use this information to decide when to add gates. We also compare how fast unwanted eigenstate components decay relative to the target. Near the middle of the spectrum, the ratio of the fastest to the slowest decay rate typically grows as $LD^2$ for folding, where $L$ is the number of spins and $D$ is the dimension of the symmetry sector. For shift-invert, the ratio depends on nearby levels and can stay of order one. In eight-spin Heisenberg simulations, the linear update reaches the energy-variance threshold in all 12 runs, compared with 9 for the nonlinear fit. In strongly disordered 12-spin chains, shift-invert reaches the threshold in 15 of 18 runs, compared with 7 for folding. Across the seven runs where both flows converge, the median ratio of shift-invert to folded measurement circuit counts is about nine.
\end{abstract}

\maketitle

\section{Introduction}\label{sec:intro}

The properties of individual eigenstates near the middle of the spectrum help distinguish thermal behavior from many-body localization~\cite{Abanin2019RMP,Alet2018CRP,Luitz2015PRB}. Classical shift-invert diagonalization can find these eigenstates directly~\cite{Pietracaprina2018}.

We seek a circuit that prepares an eigenstate near a chosen energy inside the spectrum. Standard variational imaginary-time evolution (VITE) drives a state toward the ground state~\cite{McArdle2019,Yuan2019}. Deflation finds excited states one at a time, and subspace methods optimize several states together~\cite{Higgott2019,Nakanishi2019,Ding2024,Cianci2024,Grimsley2025}. The folded-spectrum method minimizes $\langle(H-\delta)^2\rangle$ for the Hamiltonian $H$ and a chosen energy $\delta$. Squaring the energy offsets can send two levels on opposite sides of $\delta$ to nearly the same transformed energy. The resulting folded flow can suppress these nearby competitors far more slowly than levels far from $\delta$~\cite{WangZunger1994,CadiTazi2024,Zhang2021VQEX}.

Millar \textit{et al.}~\cite{Millar2026} use the inverse $(H-\delta)^{-1}$ to move levels near $\delta$ to the ends of the transformed spectrum. They formulate a nonlinear least-squares fit for each imaginary-time step that avoids applying the inverse directly. They demonstrate the method with matrix product states and describe circuit measurements for the cost function. Other approaches to finding states inside the spectrum use quantum linear-system solvers or spectral filtering~\cite{ChiewKwek2023,LinTong2020,Lee2025FQPE,Patil2026}.

A Gauss-Newton step approximates the vector of fitting errors to first order in the change to the current parameters. Minimizing the squared norm of this approximation gives a linear least-squares problem.

We derive a weighted McLachlan update for inverse-free shift-invert evolution and show that it is exactly the first Gauss-Newton step of the nonlinear fit (Sec.~\ref{sec:flow}). For the exact continuous update, we prove that the signed harmonic Rayleigh quotient cannot increase. We show that the relative fitting error equals the fraction of the descent rate lost by restricting the evolution to the circuit. This gives a shift-invert version of Chen and Wong's rule for adding circuit layers (Sec.~\ref{sec:props})~\cite{PFRT}. We also express the decay rates of shift-invert and folding in terms of the original energy levels. Comparing their fastest and slowest rates explains why folding typically becomes stiff near the middle of the spectrum (Sec.~\ref{sec:precond}).

We use the residual to decide when to add layers and use the signed quotient to check trial step sizes (Sec.~\ref{sec:alg}). We test the linear update against the nonlinear fit and summarize the comparison with folding in Sec.~\ref{sec:res}.

\section{Inverse-free circuit updates}\label{sec:flow}
%=====================================================================

We start from the shift-invert flow of Millar \textit{et al.}~\cite{Millar2026}. We work with real circuit states and a real symmetric Hamiltonian $H$. Let $\delta$ be the chosen energy and $I$ the identity operator. We choose $\delta$ away from the eigenvalues of $H$ so that $\Hd=H-\delta I$ is invertible. The operator driving the normalized imaginary-time evolution is $s\Heff$, where $\Heff=\Hd^{-1}$ and $s=\pm1$. For $s=+1$, the lowest eigenvalue of $s\Heff$ corresponds to the energy level just below $\delta$ in the original spectrum. For $s=-1$, it corresponds to the level just above $\delta$. These statements assume that the selected side contains a level. Table~\ref{tab:notation} summarizes the notation for the circuit update.

\subsection{Weighted least squares}\label{sec:mcl}

Let $\ket{\phi(\bm\theta)}$ be a normalized circuit state with real gate angles $\bm\theta=(\theta_1,\ldots,\theta_{N_\theta})$, where $N_\theta$ is the number of parameters. The columns of $T$ are the derivatives $\ket{\partial_k\phi}=\partial\ket\phi/\partial\theta_k$. A dot denotes differentiation with respect to imaginary time $\tau$, and $\ev{A}=\bra\phi A\ket\phi$ denotes the expectation of an operator $A$ at the current state.

The circuit layers preserve real states. Each layer is $e^{-i\theta G}$, with real angle $\theta$ and Hermitian generator $G$. Each Pauli string in $G$ has an odd number of $Y$ factors. Since $Y$ is imaginary and the other Pauli matrices are real, $-iG$ is real and antisymmetric, so the layer is real orthogonal. Differentiating $\langle\phi|\phi\rangle=1$ gives $2\,\mathrm{Re}\bra\phi\partial_k\phi\rangle=0$. The state and its derivatives are real, so $\bra\phi T=0$. The normalized imaginary-time flow generated by $s\Heff$ is
\begin{equation}
\ket{\dot\phi}=-s\big(\Heff-\ev{\Heff}\big)\ket\phi .\label{eq:flow}
\end{equation}
We call this the unrestricted shift-invert flow. It describes ideal evolution in the full state space under study, such as a fixed symmetry sector. To approximate this evolution with a circuit, we vary its gate angles to reproduce as much of the desired state change as possible.

Following Millar \textit{et al.}, we multiply the flow equation by $\Hd$. The inverse enters the resulting equation only through the scalar $c$.
\begin{equation}
\Hd\ket{\dot\phi}=-s\ket\phi+c\,\Hd\ket\phi,\qquad c=s\ev{\Heff}.\label{eq:flowHd}
\end{equation}
We fit $c$ as an unknown scalar, which avoids measuring $\ev{\Heff}$ directly. Varying the circuit angles can change the state only along the columns of $T$, so $\ket{\dot\phi}=T\dot{\bm\theta}$. Following McLachlan's principle~\cite{McLachlan1964}, we choose the angle velocities $\dot{\bm\theta}$ and the scalar $c$ to minimize the squared residual of Eq.~\eqref{eq:flowHd}. The norm $\|\cdot\|$ here is the ordinary state-vector norm.
\begin{equation}
R(\dot{\bm\theta},c)=\big\|\Hd T\dot{\bm\theta}-c\,\Hd\ket\phi+s\ket\phi\big\|^2 \to\min .\label{eq:R}
\end{equation}
Here $e=\ev{\Hd}$ and $q=\ev{\Hd^2}$. The weighted metric $M_\delta$ and vectors $\bm v$ and $\bm m$ are defined in Table~\ref{tab:notation}. Using these entries, we can write the error as a quadratic function.
\begin{equation}
R=\dot{\bm\theta}^{\mathsf T}M_\delta\dot{\bm\theta}-2c\,\dot{\bm\theta}^{\mathsf T}\bm m+2s\,\dot{\bm\theta}^{\mathsf T}\bm v+c^2q-2sce+1 .\label{eq:quad}
\end{equation}
Setting the derivatives with respect to $\dot{\bm\theta}$ and $c$ to zero gives the normal equations.
\begin{equation}
\underbrace{\begin{pmatrix} M_\delta & -\bm m\\ -\bm m^{\mathsf T} & q\end{pmatrix}}_{N}\!
\begin{pmatrix}\dot{\bm\theta}\\ c\end{pmatrix}
=\underbrace{\begin{pmatrix} -s\,\bm v\\ s\,e\end{pmatrix}}_{\bm b}.\label{eq:normal}
\end{equation}
Let $\bm x$ be the column vector formed by stacking $\dot{\bm\theta}$ and $c$. The entries of $N$ are the pairwise inner products of the columns of $[\Hd T,\,-\Hd\ket\phi]$, and $\bm b$ contains their inner products with $-s\ket\phi$. A null vector of $N$ gives a zero combination of those columns and therefore has zero inner product with $\bm b$. This guarantees a solution even when $N$ is singular. The Moore-Penrose pseudoinverse $N^+$ selects the solution with the smallest norm of $\bm x$, $\bm x^*=N^+\bm b$, whose components are $\dot{\bm\theta}^*$ and $c^*$. Substituting $N\bm x^*=\bm b$ into $R=\bm x^{\mathsf T}N\bm x-2\bm b^{\mathsf T}\bm x+1$ gives
\begin{equation}
R^*=1-\bm b^{\mathsf T}N^{+}\bm b .\label{eq:Rstar}
\end{equation}
In standard VITE, the corresponding system is $M\dot{\bm\theta}=V$. The ordinary tangent metric has entries $M_{kl}=\mathrm{Re}\bra{\partial_k\phi}\partial_l\phi\rangle$, and the force vector has components $V_k=-\mathrm{Re}\bra{\partial_k\phi}H\ket\phi$. When $M$ is invertible, the minimum squared residual is $L^2_{\min}=\sigma_H^2-V^{\mathsf T}M^{-1}V$, where $\sigma_H^2=\ev{H^2}-\ev{H}^2$ is the energy variance~\cite{PFRT}.

Hwang \textit{et al.} use a linear McLachlan system for the generalized eigenvalue problem $A\ket\psi=\lambda B\ket\psi$, where $A$ and $B$ are Hermitian, $\lambda$ is a generalized eigenvalue, and $\ket\psi$ is its eigenvector~\cite{Hwang2024}. The choice $A=s\Hd$ and $B=\Hd^2$ gives the objective $s\ev{\Hd}/\ev{\Hd^2}$ in their formulation. Their normal equations use the ordinary tangent metric $M$. Our fit uses the overlap of circuit derivatives weighted by $\Hd^2$ and solves for the normalization multiplier together with the angle velocities. The matrix and vector entries in Eq.~\eqref{eq:normal} can be estimated using expectation values or Hadamard tests involving $\Hd$ and $\Hd^2$.

Small eigenvalues of $N$ can produce large changes in the circuit angles. To rescale the equations, we use a diagonal matrix $S$. Each entry of $S$ is the larger of $|N_{ii}|$ and $10^{-12}$ times the largest diagonal magnitude of $N$. We solve with matrix $S^{-1/2}NS^{-1/2}$ and right-hand side $S^{-1/2}\bm b$, then multiply the solution by $S^{-1/2}$ to recover $\bm x$. In the rescaled system, we discard eigenvalues at or below $10^{-6}$ times the largest eigenvalue. Rescaling helps retain the direction associated with $c$ when $q$ is small. The proofs below use the exact least-squares solution. The numerical cutoff can change the update enough to raise the objective even with exact expectation values, so we check trial steps as described in Sec.~\ref{sec:alg}.

\begin{table}[t]
\caption{Notation for real circuit states. We write the derivative with respect to $\theta_k$ as $\ket{\partial_k\phi}=\partial\ket\phi/\partial\theta_k$.}
\label{tab:notation}
\footnotesize\setlength{\tabcolsep}{3pt}
\begin{ruledtabular}
\begin{tabular}{@{}lp{.62\columnwidth}@{}}
Symbol & Meaning\\
\hline
$\ket{\phi(\bm\theta)}$ & normalized circuit state with parameters $\bm\theta$\\
$\Hd$, $\Heff$ & $H-\delta I$ and its inverse $\Hd^{-1}$\\
$s=\pm1$ & selects levels below ($+1$) or above ($-1$) $\delta$ \\
$T$ & matrix with columns $\ket{\partial_k\phi}$ \\
$c$ & normalization multiplier\\
$e=\ev{\Hd}$, $q=\ev{\Hd^2}$ & measured scalars\\
$v_k$, $m_k$ & $\mathrm{Re}\bra{\partial_k\phi}\Hd\ket\phi$ and $\mathrm{Re}\bra{\partial_k\phi}\Hd^2\ket\phi$\\
$M_{\delta,kl}$ & weighted metric, $\mathrm{Re}\bra{\partial_k\phi}\Hd^2\ket{\partial_l\phi}$\\
$R^*$ & residual minimized over $\dot{\bm\theta}$ and $c$ [Eq.~\eqref{eq:Rstar}] \\
$R_0$ & residual minimized over $c$ with $\dot{\bm\theta}=0$ \\
$\rho=R^*/R_0$ & relative residual (growth trigger)\\
$f=e/q$ & harmonic Rayleigh quotient, with objective $sf$\\
$\sigma_H^2$ & energy variance $\ev{H^2}-\ev{H}^2$\\
$\omega_n=E_n-\delta$ & offset of eigenvalue $E_n$ from $\delta$\\
$t$ & index of the target eigenstate\\
$\gamma_n$, $\kappa$ & relaxation rates and condition number\\
\end{tabular}
\end{ruledtabular}
\end{table}

\subsection{The first Gauss-Newton step}

The weighted least-squares update also follows from the fit of Millar \textit{et al.} They approximate the state after an imaginary-time step $d\tau>0$ by minimizing the Hilbert-Schmidt (HS) distance
\begin{equation}
\mathcal D=\big\|a\Hd\ket{\phi(\bm\theta')}-(\Hd-s\,d\tau)\ket{\phi(\bm\theta)}\big\| \label{eq:HS}
\end{equation}
over the new circuit parameters $\bm\theta'$ and a scale factor $a$. The scale factor carries the norm of the variational state in the original method. To compute the first Gauss-Newton step, start from $\bm\theta'=\bm\theta$ and $a=1$. Write the trial values as $\bm\theta'=\bm\theta+\bm\Delta$ and $a=1+\alpha$. Keeping terms of first order in $(\bm\Delta,\alpha)$ gives the following residual vector.
\begin{equation}
\Hd T\bm\Delta+\alpha\,\Hd\ket\phi+s\,d\tau\ket\phi .
\end{equation}
With $\dot{\bm\theta}=\bm\Delta/d\tau$ and $c=-\alpha/d\tau$, this vector is $d\tau$ times the vector in Eq.~\eqref{eq:R}.

The squared norm of the linearized vector is therefore $d\tau^2R$. Its minimum gives the first Gauss-Newton step. Choosing the minimum-norm solution in both formulations gives $(\bm\Delta,\alpha)=d\tau(\dot{\bm\theta}^*,-c^*)$ for any $d\tau>0$. Since both increments are proportional to $d\tau$, the neglected terms in the full residual vector are $O(d\tau^2)$. Dividing that vector by $d\tau$ and taking its squared norm gives $\mathcal D^2/d\tau^2=R^*+O(d\tau)$. On the test circuit, the difference in the angle changes from the locally optimized nonlinear fit and the linear update scales as $d\tau^2$. A similar small-step relation between fidelity optimization and McLachlan evolution has been established for real-time dynamics~\cite{SM,Barison2021}.

\section{Descent and residual-triggered growth}\label{sec:props}

The linear solve gives the smallest fitting error $R^*$ for the current circuit. To see how much changing the angles helps, we compare $R^*$ with $R_0$, the smallest error when all angles are held fixed and only the scalar $c$ is fitted.

\begin{lemma}[Zero-velocity residual]\label{lem:R0}
Let $q>0$. If the circuit parameters are held fixed ($\dot{\bm\theta}=0$) and only $c$ is optimized, the minimum residual is $R_0=\sigma_H^2/q$. Thus $0\le R^*\le R_0$. The residual $R_0$ vanishes exactly when $\ket\phi$ is an eigenstate.
\end{lemma}
\noindent\textit{Proof.} At $\dot{\bm\theta}=0$, completing the square in Eq.~\eqref{eq:quad} gives $R=q(c-se/q)^2+1-e^2/q$, since $s^2=1$. The minimum is $R_0=(q-e^2)/q=\sigma_H^2/q$. Allowing $\dot{\bm\theta}$ to vary can only lower the minimum, and a squared norm is nonnegative, so $0\le R^*\le R_0$. Finally, $\sigma_H^2=\|(H-\ev H I)\ket\phi\|^2$, which vanishes exactly when $H\ket\phi=\ev H\ket\phi$. $\square$

\begin{lemma}[Resolvent estimator]\label{lem:c}
For invertible $\Hd$, $|c^*-s\ev{\Heff}|\le\sqrt{R^*\ev{\Heff^2}}$.
\end{lemma}
\noindent\textit{Proof.} Let $\ket{r_*}=\Hd T\dot{\bm\theta}^*-c^*\Hd\ket\phi+s\ket\phi$ be the optimal residual vector, so $\|\ket{r_*}\|^2=R^*$. Since $\Heff\Hd=I$, multiplying by $\bra\phi\Heff$ cancels $\Hd$ in the first two terms. The first term vanishes because $\bra\phi T=0$, and normalization gives the second term $-c^*$. Thus $\bra\phi\Heff\ket{r_*}=s\ev{\Heff}-c^*$. Cauchy-Schwarz bounds its magnitude by $\|\Heff\ket\phi\|\sqrt{R^*}$. Since $\Heff$ is Hermitian, $\|\Heff\ket\phi\|^2=\ev{\Heff^2}$, giving the bound. $\square$

Thus $sc^*$ estimates the expectation value of the inverse, $\ev{(H-\delta)^{-1}}$, using the same measurements as the update. The bound contains both the fitting error and $\|\Heff\ket\phi\|$. The latter can be large if the state has appreciable weight on a level close to $\delta$. We use the fitted $c^*$ to help choose the trial step size in Sec.~\ref{sec:alg}.

To connect the error ratio $R^*/R_0$ to the decrease in the objective, define the weighted inner product $\langle\psi,\chi\rangle_w=\bra\psi\Hd^2\ket\chi$ and its norm $\|\psi\|_w=\sqrt{\langle\psi,\psi\rangle_w}$. Factoring $\Hd$ out of the residual vector in Eq.~\eqref{eq:R} gives
\[
R(\dot{\bm\theta},c)
=\big\|T\dot{\bm\theta}-c\ket\phi+s\Heff\ket\phi\big\|_w^2 .
\]
The fit finds the vector $T\dot{\bm\theta}-c\ket\phi$ closest to $-s\Heff\ket\phi$ in the weighted norm. The available vectors form the span of the columns of $T$ and the state $\ket\phi$. We write $\Pi$ for the weighted orthogonal projection onto this space.

Our objective is $sf$, where $s$ is the sign selecting the target side of $\delta$ and $f$ is the harmonic Rayleigh quotient from harmonic Ritz methods~\cite{Morgan1991,Paige1995}. The proposition below describes how this objective changes during exact continuous evolution on the circuit.
\begin{equation}
f(\phi)=\frac{\ev{\Hd}}{\ev{\Hd^2}}=\frac eq .\label{eq:f}
\end{equation}
Let $\{\ket n\}$ be an orthonormal eigenbasis of $H$, with energies $E_n$ and offsets $\omega_n=E_n-\delta$. At eigenstate $\ket n$, the quotient is $f=1/\omega_n$. The weighted gradient $\nabla_w f$ is defined through the first-order change in $f$ along a real direction $\ket\chi$, given by $\mathrm Df(\phi)[\chi]=\langle\chi,\nabla_w f\rangle_w$.

\begin{proposition}[Descent and residual]\label{prop:harm}
Assume $\Hd$ is invertible and $\sigma_H^2>0$.
\begin{itemize}
\item[(a)] The state velocity given by the exact least-squares solution is $T\dot{\bm\theta}^*=-s\tfrac q2\Pi\nabla_w f+\mu\ket\phi$, where $\mu=c^*-sf$ ensures $\bra\phi T\dot{\bm\theta}^*=0$. The signed quotient changes at the rate
\begin{equation}
\frac{d(sf)}{d\tau}=-\frac q2\|\Pi\nabla_w f\|_w^2\le0 .\label{eq:descent}
\end{equation}
\item[(b)] $R_0=\tfrac{q^2}{4}\|\nabla_w f\|_w^2$ and $R^*=\tfrac{q^2}{4}\|(I-\Pi)\nabla_w f\|_w^2$, so
\begin{equation}
\rho\equiv\frac{R^*}{R_0}=1-\frac{\|\Pi\nabla_w f\|_w^2}{\|\nabla_w f\|_w^2}\in[0,1]\label{eq:rho}
\end{equation}
measures the fraction of the descent rate lost by restricting the state to the circuit. The comparison is with unrestricted evolution starting from the same state.
\item[(c)] The minimum of $sf$ over all normalized states is $\min_n s/\omega_n$. It is attained in the eigenspace of the level closest to $\delta$ on the side selected by $s$. If that side contains no levels, the minimum is attained at the level farthest from $\delta$.
\end{itemize}
\end{proposition}
\noindent\textit{Proof.}
For (a), extend $f$ to nonzero real vectors by using the same quotient of quadratic forms. Differentiating the numerator and denominator in the direction $\ket\chi$ gives
\begin{align*}
\mathrm Df(\phi)[\chi]
&=\frac{2}{q}\bra\chi(\Hd-f\Hd^2)\ket\phi\\
&=\frac{2}{q}\langle\chi,(\Heff-fI)\phi\rangle_w.
\end{align*}
The last step uses $\Hd^2\Heff=\Hd$. Since $f$ is invariant under rescaling of $\ket\phi$, the derivative in the direction $\ket\phi$ vanishes. Hence
\begin{equation}
\nabla_w f=\frac{2}{q}(\Heff-fI)\ket\phi,\qquad
\langle\phi,\nabla_w f\rangle_w=0.
\end{equation}
Using $\Pi\ket\phi=\ket\phi$ and the gradient formula, the weighted projection gives
\begin{align}
T\dot{\bm\theta}^*-c^*\ket\phi
  &=-s\Pi\Heff\ket\phi \nonumber\\
  &=-s\,\frac q2\Pi\nabla_w f-s f\ket\phi .
\end{align}
Adding $c^*\ket\phi$ gives the velocity in (a). The chain rule gives $d(sf)/d\tau=\langle T\dot{\bm\theta}^*,s\nabla_w f\rangle_w$. The term along $\ket\phi$ vanishes by weighted orthogonality. The remaining term gives Eq.~\eqref{eq:descent} because $\langle\Pi\nabla_w f,\nabla_w f\rangle_w=\|\Pi\nabla_w f\|_w^2$.

For (b), $R^*$ is the squared weighted norm of $(I-\Pi)s\Heff\ket\phi$. Since $\Heff\ket\phi=(q/2)\nabla_w f+f\ket\phi$ and $(I-\Pi)\ket\phi=0$, the part outside the projection space is $s(q/2)(I-\Pi)\nabla_w f$. With the angles held fixed, the fit projects onto the span of $\ket\phi$ alone. The weighted gradient is orthogonal to that span, so its full norm enters $R_0$. The Pythagorean identity for the two orthogonal parts of $\nabla_w f$ then gives Eq.~\eqref{eq:rho}.

In the full state space of Eq.~\eqref{eq:flow}, the norm-preserving tangent directions together with $\ket\phi$ span the space. Setting $\Pi=I$ in Eq.~\eqref{eq:descent} gives the unrestricted descent rate at the same state. The circuit retains a fraction $1-\rho$ of that rate.

For (c), let $p_n=|\langle n|\phi\rangle|^2$ be the weight of eigenstate $n$. The denominator is $q=\sum_n p_n\omega_n^2$, so
\begin{equation}
sf=\sum_n\frac{p_n\omega_n^2}{q}\,\frac{s}{\omega_n}.
\end{equation}
The coefficients $p_n\omega_n^2/q$ are nonnegative and sum to one. The average reaches its lower bound precisely when the state lies in the eigenspace with the smallest $s/\omega_n$. On the selected side, $s/\omega_n=-1/|\omega_n|$, so the closest level minimizes it. On the opposite side $s/\omega_n=+1/|\omega_n|$, so if the selected side is empty the farthest level minimizes it. $\square$

For standard McLachlan imaginary-time evolution, the objective is the energy and the update follows its natural gradient. The Fubini-Study metric also defines gradient flows for other objectives~\cite{Stokes2020,Shi2026}. Proposition~\ref{prop:harm} relates the weighted shift-invert update to the decrease in $sf$.

\paragraph{Consequences for circuit growth.}
We use $\rho$ to decide when to add a gate layer. If $\rho$ is close to one, changing the existing angles captures little of the available decrease in $sf$.

In adaptive variational quantum imaginary-time evolution (AVQITE), the circuit grows when the McLachlan distance exceeds a fixed threshold~\cite{Gomes2021AVQITE,Getelina2024AVQITE}. Chen and Wong use the ratio $L^2_{\min}/\sigma_H^2$ to decide when to append the next layer from a fixed schedule in ordinary VITE~\cite{PFRT}.

A new layer at zero angle acts as the identity. It keeps the state, $R_0$, and the existing directions of motion unchanged, and it may give the fit an additional direction. The enlarged space can only reduce the smallest fitting error, so $\rho$ can decrease or stay the same. If the circuit stops moving, $T\dot{\bm\theta}^*=0$ and Eq.~\eqref{eq:descent} gives $\Pi\nabla_w f=0$. When the energy variance is still positive, Eq.~\eqref{eq:rho} then gives $\rho=1$. A threshold $\epsilon<1$ therefore prompts the algorithm to try the next available layer. If that layer supplies a direction that lowers $sf$, the state can resume moving.

\paragraph{Metric reuse.}
The weighted metric is expensive to measure because it has an entry for each pair of circuit angles. We test estimating $M_\delta$ once and reusing those entries for several updates.

Write $\nabla_{\bm\theta}$ for the ordinary gradient with respect to the circuit angles. Since $\nabla_{\bm\theta}e=2\bm v$ and $\nabla_{\bm\theta}q=2\bm m$, the quotient rule gives $\nabla_{\bm\theta}(sf)=(2s/q)(\bm v-f\bm m)$. The last row of Eq.~\eqref{eq:normal} gives $c=(se+\bm m^{\mathsf T}\dot{\bm\theta})/q$. Substituting it into the first row yields
\begin{equation}
\left(M_\delta-\frac{\bm m\bm m^{\mathsf T}}q\right)\dot{\bm\theta}
=-\frac q2\nabla_{\bm\theta}(sf).
\label{eq:schur-descent}
\end{equation}
Let $\widetilde M_\delta$ be the metric used when some entries come from an earlier state. The vectors and scalars still come from the current state. Solving Eq.~\eqref{eq:schur-descent} with $S_{\mathrm{reuse}}=\widetilde M_\delta-\bm m\bm m^{\mathsf T}/q$ on the left gives the following rate of change when $S_{\mathrm{reuse}}$ is positive definite.
\[
\nabla_{\bm\theta}(sf)^{\mathsf T}\dot{\bm\theta}
=-\frac q2\,\nabla_{\bm\theta}(sf)^{\mathsf T}
S_{\mathrm{reuse}}^{-1}\nabla_{\bm\theta}(sf).
\]
For this exact solve, $sf$ decreases whenever the gradient with respect to the circuit angles is nonzero. The identity relating $\rho$ to the descent rate uses the metric at the current state. We therefore check for circuit growth on steps that remeasure the metric.

\section{Spectral conditioning of the exact flows}\label{sec:precond}

The previous section describes how closely the circuit can follow the desired evolution. Here we ask how fast unwanted eigenstate components decay relative to the target in the unrestricted flow. Shift-invert and folding are established ways to transform an interior eigenvalue problem~\cite{Parlett1998,WangZunger1994}. We compare the spread of decay rates that each transformation produces.

Write $\ket\phi=\sum_n a_n\ket n$, with amplitude $a_n=\langle n|\phi\rangle$. Assume the initial state has nonzero amplitude $a_t(0)$ on the target $\ket t$. For each competing level $n\ne t$, write its amplitude relative to the target as $r_n=a_n/a_t$. These ratios obey $r_n(\tau)=r_n(0)e^{-\gamma_n\tau}$ with the rates $\gamma_n$ derived below. For positive rates, the condition number $\kappa=\gamma_{\max}/\gamma_{\min}$ is the ratio of the fastest and slowest decay rates over $n\ne t$. We write $\kappa_{\rm SI}$ for shift-invert and $\kappa_{\rm F}$ for folding.

\begin{proposition}[Conditioning near the target]\label{prop:cond}
Choose a level $t$ with the smallest $|\omega_n|$ and set $s=-\operatorname{sgn}(\omega_t)$ to target its side of $\delta$. Assume $E_t$ is nondegenerate. Equation~\eqref{eq:kSI} also assumes at least one other level on the target side and one level on the opposite side.
\begin{itemize}
\item[(a)] The shift-invert flow in Eq.~\eqref{eq:flow} has rates $\gamma_n^{\rm SI}=s(1/\omega_n-1/\omega_t)>0$ and condition number
\begin{equation}
\kappa_{\rm SI}=\Big(1+\frac{|\omega_t|}{|\omega_v|}\Big)\frac{|\omega_u|}{|\omega_u|-|\omega_t|},\label{eq:kSI}
\end{equation}
where $u$ is the competing level closest to $\delta$ on the target side and $v$ is the closest level to $\delta$ on the opposite side. Since $|\omega_v|\ge|\omega_t|$, the factor $1+|\omega_t|/|\omega_v|$ is at most 2.
\item[(b)] For the folded flow $\ket{\dot\phi}=-(F-\ev F)\ket\phi$ with $F=\Hd^2$, the rates are $\gamma^{\rm F}_n=\omega_n^2-\omega_t^2$. Its condition number is
\begin{equation}
\kappa_{\rm F}=\frac{\omega_{\max}^2-\omega_t^2}{\omega_{u'}^2-\omega_t^2},\label{eq:kF}
\end{equation}
where $u'$ is the competing level closest to $\delta$ and $\omega_{\max}$ is an offset of largest magnitude. A level at $E=\delta-\omega_t$ is as far from $\delta$ as the target. After squaring, the two levels have the same transformed energy and their amplitude ratio stays constant. This zero decay rate gives $\kappa_{\rm F}=\infty$ if any other rate is positive.
\end{itemize}
\end{proposition}
\noindent\textit{Proof.}
Let $A$ be the operator generating the normalized imaginary-time flow, with $A\ket n=\lambda_n\ket n$. Each amplitude obeys $\dot a_n=-(\lambda_n-\ev A)a_n$. Differentiating $a_n/a_t$ cancels the common normalization term $\ev A$ and gives $\dot r_n=-(\lambda_n-\lambda_t)r_n$. Thus $\gamma_n=\lambda_n-\lambda_t$. Substituting $\lambda_n=s/\omega_n$ for shift-invert or $\lambda_n=\omega_n^2$ for folding gives the stated rates.

For (a), a level on the target side has rate $1/|\omega_t|-1/|\omega_n|$. It increases with $|\omega_n|$ and stays below $1/|\omega_t|$, so the smallest rate is at $u$. An opposite-side level has rate $1/|\omega_t|+1/|\omega_n|$. It exceeds $1/|\omega_t|$ and is largest at $v$. Dividing these two extreme rates gives Eq.~\eqref{eq:kSI}. For (b), the rates increase with $|\omega_n|$. The smallest is $\omega_{u'}^2-\omega_t^2$, and the largest is $\omega_{\max}^2-\omega_t^2$. Their ratio gives Eq.~\eqref{eq:kF} when the smallest rate is positive. At the mirror energy the squared offsets agree, so the rate is zero. $\square$

\paragraph{Spectral edges.}
With a shift near a spectral edge, the target can be the only level on one side of $\delta$. Its transformed energy under $s\Heff$ is negative and the competing energies are positive. In that case every decay rate includes the same contribution $1/|\omega_t|$ from the target.

When $t$ is alone on its side of $\delta$, every competing rate exceeds $1/|\omega_t|$. The largest is $1/|\omega_t|+1/|\omega_v|$, so $\kappa_{\rm SI}\le 1+|\omega_t|/|\omega_v|\le2$. If $\delta$ lies outside the spectrum, all levels lie on the target side. The smallest rate is then set by the next-closest level $u$, and the largest is $1/|\omega_t|-1/|\omega_{\max}|$. The first factor in Eq.~\eqref{eq:kSI} becomes $1-|\omega_t|/|\omega_{\max}|$. If the target energy is degenerate, components of the state with that same energy have zero relative decay rate.

For a nondegenerate ground state, take $\delta=E_0-\xi$ with $\xi>0$ and $s=-1$. Let $E_0$, $E_1$ and $E_{\max}$ denote the ground-state, first-excited-state and highest energies. The original gap is $\Delta_0=E_1-E_0$ and the bandwidth is $B=E_{\max}-E_0$. Millar \textit{et al.} derive the ground-state gap of the shift-invert operator~\cite{Millar2026}. For the shift chosen here this gap is $\Delta_{\rm SI}=1/\xi-1/(\xi+\Delta_0)$. Dividing by the transformed bandwidth $B_{\rm SI}=1/\xi-1/(\xi+B)$ gives the relative gap
\begin{equation}
\frac{\Delta_{\rm SI}}{B_{\rm SI}}
=\frac{\Delta_0}{B}\frac{B+\xi}{\Delta_0+\xi}.
\label{eq:relative-gap}
\end{equation}
The shift-invert transformation increases the ratio of the ground-state gap to the bandwidth by the factor $(B+\xi)/(\Delta_0+\xi)$. As the shift approaches the ground-state energy ($\xi\to0$), the gap becomes almost as large as the transformed bandwidth. The slowest and fastest competing components then decay at nearly the same rate.

\paragraph{Typical scaling near mid-spectrum.}
As the number $L$ of spins increases, the energy levels near the middle of the spectrum become more closely spaced. For shift-invert, the key question is how the target's separation from the next level on the same side compares with its distance from the shift. If the separation $|\omega_u|-|\omega_t|$ is comparable to $|\omega_t|$ or larger, both factors in Eq.~\eqref{eq:kSI} stay of order one. If the separation is much smaller than $|\omega_t|$, the next level decays slowly relative to the fastest components.

Folding squares the small energy offsets of the levels nearest $\delta$. Their transformed energies can be so close that a competing component remains appreciable after components far from $\delta$ have decayed. The largest offset is of order the bandwidth $B$, so the fastest rate is of order $B^2$. For the slowest rate, suppose the two levels closest to $\delta$ have offsets of order the local spacing $\Delta$ and that their squared offsets differ by order $\Delta^2$. The slowest rate is then of order $\Delta^2$. For a local chain of $L$ spins, suppose $B\propto L$ and a central band of width proportional to $\sqrt L$ contains a number of levels proportional to the symmetry-sector dimension $D$. The typical spacing in that band is then of order $\sqrt L/D$, giving
\begin{equation}
\kappa_{\rm F}\sim \frac{B^2}{\Delta^2}\propto L D^2 .
\label{eq:kFscaling}
\end{equation}
If the two closest levels lie almost symmetrically around $\delta$, their squared offsets can differ by even less than $\Delta^2$. For a particular spectrum, Eqs.~\eqref{eq:kSI} and \eqref{eq:kF} give the condition numbers directly from its energy levels.

\paragraph{Implications for time stepping.}
In explicit Euler, the fastest decay limits the step size because a step that is too large can amplify that component. Once the step size is small enough for stability, the slowest component sets how long the integration needs to run to suppress all the unwanted levels.

For positive rates, an explicit Euler step of size $h$ multiplies each amplitude ratio $r_n$ by $1-h\gamma_n$. The multiplier of largest absolute value occurs at the fastest or slowest rate. The choice $h=2/(\gamma_{\min}+\gamma_{\max})$ makes the two extreme multipliers equal in magnitude and opposite in sign, minimizing the largest magnitude. The resulting maximum is $b_{\mathrm{E}}=(\kappa-1)/(\kappa+1)$. For large $\kappa$, this value is close to one, so the slowest components shrink little per step.

Let $p_{\max}=\max_{n\ne t}p_n(0)$ be the largest initial competing weight and $p_t(0)$ the initial target weight. Since $p_n/p_t=|r_n|^2$, after $m$ steps every competing weight ratio is bounded by $[p_{\max}/p_t(0)]b_{\mathrm{E}}^{2m}$. For $\kappa\gg1$, $-2\ln b_{\mathrm{E}}\simeq4/\kappa$. When $p_{\max}/p_t(0)>\eta>0$, the resulting estimate for the number of steps sufficient to reach tolerance $\eta$ is $(\kappa/4)\ln[p_{\max}/(p_t(0)\eta)]$.

\begin{figure}[t]
\includegraphics[width=\columnwidth]{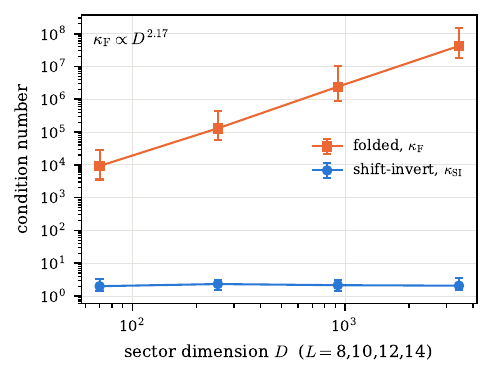}
\caption{Condition numbers for the exact shift-invert (blue) and folded (orange) flows. The target is the level closest to $\delta=0$ in each disordered Heisenberg chain. We use the zero-magnetization sector ($S^z=0$), with dimension $D$, for chains of length $L=8$, 10, 12, and 14. Points and bars show the median and interquartile range over 80 realizations per size, with 20 for each disorder strength $W\in\{2,4,6,10\}$. The longitudinal fields are uniform on $[-W,W]$ in units where the exchange coupling is one. The label gives the power-law fit for the median $\kappa_{\rm F}$.}
\label{fig:cond}
\end{figure}

Figure~\ref{fig:cond} compares the two condition numbers calculated from the exact spectra. The median shift-invert condition number stays near 2 from 8 to 14 spins. The median folded condition number grows by more than three orders of magnitude and fits a power law $D^{2.17}$. After dividing $\kappa_{\rm F}$ by $L$, as suggested by Eq.~\eqref{eq:kFscaling}, the fitted power of $D$ is $2.03$, close to the predicted value of 2.

\begin{figure*}[t]
\includegraphics[width=\textwidth]{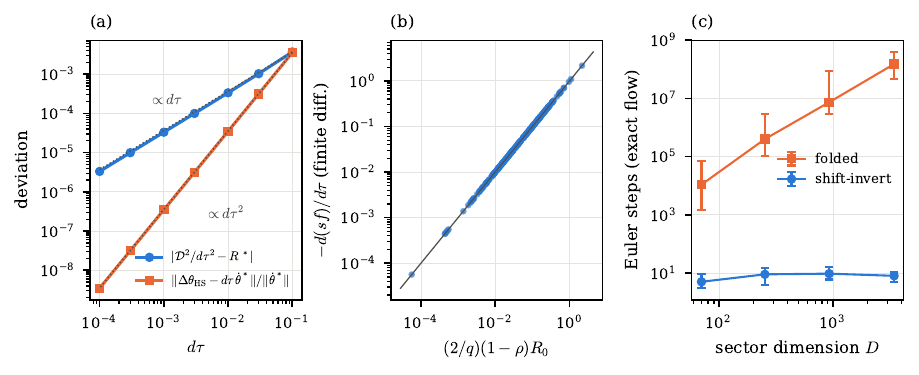}
\caption{Numerical checks of the theory. (a) Scaling with step size $d\tau$ on one eight-spin circuit. The two curves show $|\mathcal D^2/d\tau^2-R^*|$ at the linear update and the norm of the difference between the linear and locally optimized nonlinear angle changes, divided by $\|\dot{\bm\theta}^*\|$. (b) The magnitude of the descent rate from finite differences compared with Eq.~\eqref{eq:descent} on 300 random circuits. The line marks equality. (c) The number of fixed-size Euler steps required to reduce every competing weight ratio $p_n/p_t$ to $10^{-6}$ or less, starting from the warm-start bitstring. These counts use the exact decay rates of the unrestricted flows. Points and bars show medians and interquartile ranges for $L=8$, 10, 12, and 14.}
\label{fig:verify}
\end{figure*}

In Fig.~\ref{fig:verify}(a), the difference between the linear and locally optimized nonlinear angle changes shrinks as $d\tau^2$. The linear solve therefore captures the leading change in the angles on the test circuit. The agreement in panel (b) supports using $\rho$ to assess how much of the available descent the circuit misses.

Panel (c) shows the cost of widely separated decay rates in the unrestricted flows. For folding, the fastest decay limits the stable Euler step, and the slowest component needs many such steps to fade. The median count rises from about $11{,}000$ at 8 spins to $150$ million at 14 spins. Shift-invert keeps the decay rates comparable, so the median stays between 5 and 10 steps across the tested sizes. The supplement gives details of the numerical checks~\cite{SM}.

\section{Circuit realization}\label{sec:alg}

The linear update in Eq.~\eqref{eq:normal} uses the current state and its derivatives with respect to the circuit angles. It applies to any differentiable circuit that prepares real normalized states under the Hamiltonian and shift assumptions in Sec.~\ref{sec:flow}. With a fixed circuit, $\rho$ tells us how much descent the available angles miss. An adaptive implementation can use $\rho$ to decide when to grow and test gates from an operator pool to find a layer that reduces it.

In the exact projected flow, $\rho=0.9$ means the circuit captures one tenth of the descent rate available to the unrestricted flow. In the benchmarks, we append the next layer with its angle set to zero when the estimated $\rho$ exceeds $0.9$ and the schedule has layers left.

For the benchmarks, we use the fixed layer order of pool-free dynamic VITE~\cite{PFRT}. This order is built from nested commutators of $H$ with a parent Hamiltonian and lets us choose each new layer without screening an operator pool during the run. For a starting bitstring $\ket b$, the parent is $H_0=-\sum_j(-1)^{b_j}Z_j$, where $b_j$ is the bit at site $j$ and $Z_j$ is the Pauli $Z$ operator on that site. The state $\ket b$ minimizes each term and is the ground state of $H_0$. For a given starting bitstring, changing $\delta$ leaves the layer order unchanged because $[\Hd,A]=[H,A]$ for any operator $A$.

An extra layer can have little effect on the residual at the current state. In the shift-invert runs, if a new layer lowers $\rho$ by less than $1\%$ of its previous value, we keep the layer and stop adding layers for that step. We update the angles before testing for further growth.

We group Pauli strings using the spatial symmetries common to $H$ and $H_0$ and, when conserved, the total spin component $S^z=\tfrac12\sum_j Z_j$. The supplement gives the grouping procedure. If the only shared spatial symmetry is the identity, a group contains a single string or a collection of strings grouped by $S^z$. Strings in an $S^z$ group act on the same sites and have $Z$ at the same sites. On the other sites where they act, the factors are $X$ or $Y$. Each string has an odd number of $Y$ factors.

\begin{lemma}[Exact compilation]\label{lem:compile}
Under these assumptions, let $\mathcal C$ be a layer class and let $a_P$ be the real coefficient of the Pauli string $P\in\mathcal C$ before normalization. The layer generator is $G_{\mathcal C}=\sum_{P\in\mathcal C}a_P P/a_{\max}$ with $a_{\max}=\max_{P\in\mathcal C}|a_P|>0$. The strings commute pairwise, so a layer with angle $\theta$ is exactly the following product of Pauli rotations.
\begin{equation}
e^{-i\theta G_{\mathcal C}}=\prod_{P\in\mathcal C}e^{-i\theta a_P P/a_{\max}} .
\end{equation}
\end{lemma}
\noindent\textit{Proof.}
A layer with one string is already a single Pauli rotation. For $P,Q\in\mathcal C$ in a grouped layer, let $n_{YX}$ count the sites with $Y$ in $P$ and $X$ in $Q$, and let $n_{XY}$ count the reverse assignments. The difference between the two strings' numbers of $Y$ factors is $n_{YX}-n_{XY}$. Those numbers are both odd, so their difference is even, and $n_{YX}+n_{XY}$ is even as well. Exchanging $P$ and $Q$ introduces one minus sign at each of these sites because $XY=-YX$. All remaining factors commute site by site. Thus $PQ=(-1)^{n_{YX}+n_{XY}}QP=QP$. The exponential of a sum of commuting terms is the product of their exponentials, which gives the stated decomposition. $\square$

We use $\Lambda=|c^*|+\|T\dot{\bm\theta}^*\|$ to set the initial trial step. We cap the nominal step $d\tau$ at $\beta/\Lambda$, where $\beta$ is a dimensionless factor. Thus the first trial is $h_0=\min(d\tau,\beta/\Lambda)$, with $d\tau=\beta=0.1$ in the standard runs. At an eigenstate with energy $E$, $\Hd\ket\phi=(E-\delta)\ket\phi$. Choosing $c=s/(E-\delta)$ and $\dot{\bm\theta}=0$ makes the residual in Eq.~\eqref{eq:R} zero. Every exact minimizing solution has this value of $c$ and zero state velocity because $\Hd$ is invertible and $T\dot{\bm\theta}$ is orthogonal to $\ket\phi$. Thus $\Lambda=1/|E-\delta|$, and the step cap is $\beta|E-\delta|$, as in the small-step criterion of Millar \textit{et al.}~\cite{Millar2026}.

We evaluate $sf$ at the state proposed by each trial step. If it is no greater than at the current state, we accept the step. Otherwise we halve it and try again. The benchmark code tests up to eight sizes. If all eight trials fail, it applies $h_0/256$ without testing that size. The objective can rise on such a step. We use energy variance to decide whether a run has converged.

The weighted metric has $O(N_\theta^2)$ entries because each entry corresponds to a pair of circuit angles. Estimating an entry involves measurements of $\Hd^2$. The supplement gives the rules for choosing the starting state and sign, constructing and compiling layers, and counting measurement circuits~\cite{SM}.

\section{Numerical results}\label{sec:res}

We simulated circuits for random-field Heisenberg chains in the zero-magnetization sector and counted a run as converged when the energy variance fell below $10^{-6}$. On eight-spin chains, the linear update converged in 12 of 12 runs and the nonlinear fit in 9 of 12. The nonlinear solver used the final circuit architecture from the corresponding linear run. Both methods reached the same eigenstate in all nine runs where both converged. Across the 12 pairs, the median ratio of the nonlinear to linear estimated measurement circuit counts was 12. On strongly disordered 12-spin chains under the same layer and step budgets, shift-invert converged in 15 of 18 runs and folding in 7 of 18. In the seven runs where both converged, shift-invert used about nine times as many measurement circuits at the median. The supplement reports the full benchmarks, including how convergence depends on the layer budget and how closely the prepared eigenstate matches the target energy~\cite{SM}.

\section{Conclusions}\label{sec:conc}

We derived a weighted McLachlan update for preparing eigenstates near a chosen energy. The circuit angles are updated by solving a linear least-squares problem using matrix elements of the shifted Hamiltonian and its square. This update is exactly the first Gauss-Newton step of the nonlinear inverse-free fit of Millar \textit{et al.}~\cite{Millar2026}. The same fit estimates the expectation value of the inverse, with an error bound that depends on the fitting residual and the current state.

We proved that the signed harmonic Rayleigh quotient decreases or stays constant along the exact continuous circuit evolution. Away from an eigenstate, the normalized residual gives the fraction of the unrestricted descent rate that the circuit misses. This provides a quantitative criterion for adding layers and applies to any differentiable circuit that prepares real normalized states under the assumptions of Sec.~\ref{sec:flow}.

For the unrestricted flows, we derived condition numbers from the decay rates of unwanted eigenstate components. Near the middle of the spectrum, the folded condition number typically grows as $LD^2$ under the spectral assumptions of Sec.~\ref{sec:precond}. The shift-invert condition number depends on the levels near the shift and can remain of order one as the spectrum grows denser. This difference explains why the exact folded flow can need far more explicit time steps to suppress unwanted components.

The weighted projection framework suggests extensions to other rational spectral filters for targeting interior eigenstates. A convergence theory that accounts for both the filtered spectrum and the directions available to the circuit could explain when the evolution converges to the intended eigenstate, stalls away from an eigenstate, or settles on a nearby level.

\begin{acknowledgments}
The National Science and Technology Council (Taiwan) supported this work under grant NSTC 114-2112-M-182-002-MY3. Chang Gung Memorial Hospital provided support under grant BMRPL94.
\end{acknowledgments}

\section*{Data availability}
The code is available at \url{https://github.com/plain12356/ITEV-for-excited-state-preparation}.

\end{document}